\documentclass[aps,prb,reprint,superscriptaddress,longbibliography,floatfix]{revtex4-2}

\usepackage[T1]{fontenc}
\usepackage{amsmath,amssymb}
\usepackage{braket}
\usepackage{graphicx}
\usepackage{xcolor}
\usepackage{hyperref}
\hypersetup{colorlinks=true, linkcolor=blue!50!black, citecolor=blue!50!black, urlcolor=blue!50!black}

\begin{document}

\title{Nonstabilizerness of the half-filled Hubbard chain}

\author{Jose Soto-Garcia}
\email{jose.sotogarcia@physics.ox.ac.uk}
\affiliation{Rudolf Peierls Centre for Theoretical Physics, University of Oxford, Clarendon Laboratory, Oxford OX1 3PU, United Kingdom}

\author{Nahual Sobrino}
\affiliation{The Abdus Salam International Centre for Theoretical Physics, Strada Costiera 11, 34151 Trieste, Italy}

\date{\today}

\begin{abstract}
Fermionic Gaussian states can exhibit extensive nonstabilizerness,
or magic, despite being efficiently simulable on a classical
computer. We investigate the interplay between fermionic
non-Gaussianity and qubit magic, quantified by the R\'enyi-2
stabilizer entropy, in the ground state of the half-filled Hubbard
chain. We show that strong repulsive interactions maximize
non-Gaussianity while removing an extensive amount of magic.
In the site-orbital basis, the noninteracting ground state has
exactly the magic of two independent XX chains. As charge
fluctuations are suppressed, the ground-state magic approaches
that of a single antiferromagnetic Heisenberg chain, falling below
half its noninteracting value. Combining exact Pauli summation with
Pauli sampling of matrix product states, we find that the maximal
interaction-induced increase in magic remains of order one on open
chains and is consistent with logarithmic growth on rings up to
$32$ sites. The interaction also redistributes the spectral weight
among Pauli strings, with the magic capacity reaching a maximum at
intermediate coupling. We derive an exact relation between the
weight of Pauli strings that change the local occupation parity and
the double occupancy. Our results demonstrate that the suppression
of charge fluctuations can simultaneously maximize fermionic
non-Gaussianity and substantially reduce qubit magic.
\end{abstract}

\maketitle

\section{Introduction}
\label{sec:intro}

Entanglement measures how far a many-body state is from a product state, but it does not tell us how hard the state is to simulate or to prepare. Stabilizer states can be highly entangled and are still efficiently simulable on a classical computer~\cite{AaronsonGottesman2004}. What they lack is nonstabilizerness, or magic. Clifford circuits acting on computational-basis states generate only stabilizer states, so universal fault-tolerant quantum computation needs a non-Clifford resource, which is usually supplied by injecting magic states~\cite{BravyiKitaev2005}. Measures of magic also bound the cost of several classical simulation methods for circuits that are close to Clifford~\cite{Pashayan2015,BravyiGosset2016}.

The stabilizer R\'enyi entropies (SREs)~\cite{Leone2022} have made magic a practical quantity in many-body physics. They are defined from the expectation values of Pauli strings, can be measured in experiments~\cite{HaugLeeKim2024,Oliviero2022npj,HaugKim2023,TirritoFlatness2024,Bluvstein2024}, and can be computed with tensor networks and Pauli sampling~\cite{LamiCollura2023,TarabungaPauli2024,HaugPiroli2023mps,TarabungaMarkov2023,DingWangYan2025}. They have been applied to critical spin chains~\cite{OlivieroIsing2022,Frau2024,Frau2025,Hoshino2026}, to frustrated ones~\cite{Odavic2023}, and to other fermionic systems~\cite{BeraSchiro2025,Brokemeier2025,Seibert2026, Fang2026}. A related measure, the mana~\cite{Veitch2014}, is defined for odd local dimension and has been used, for example, for three-state Potts chains \cite{White2021, Tarabunga2024}. For Hubbard chains near half filling, Ref.~\cite{Jha2026} computed bounds on the nonlocal magic, the part that local unitaries on the two sides of a cut cannot remove. Here we study the SREs of the full ground state of interacting electrons with spin, which can be compared with the familiar charge and spin observables.

Even in the absence of interactions, fermionic ground states can exhibit magic. Slater determinants are fermionic Gaussian states and admit an efficient classical description in terms of their two-point correlation functions~\cite{BravyiFLO2005}. Nevertheless, a generic Slater determinant has nonzero stabilizer R\'enyi entropies~\cite{Collura2024,TirritoMonitored2026}. The origin of this distinction lies in the choice of single-particle basis. In the eigenbasis of the single-particle Hamiltonian, the free-fermion ground state is a computational-basis state and hence has zero magic. In the basis of site orbitals, the same state generally has finite magic. For a fixed choice of orbitals, the SREs are invariant under the fermion-to-qubit encodings considered here (Sec.~\ref{sec:model}).

A complementary measure of complexity in fermionic systems is non-Gaussianity, which quantifies the departure of a state from the set of Gaussian states~\cite{GottliebMauser2007,Turner2017,GottliebMauser2005,Lumia2024}. For pure states with fixed particle number, it measures correlations beyond a single Slater determinant and is invariant under changes of the single-particle basis. Magic and non-Gaussianity thus capture different aspects of the complexity of a many-body state~\cite{Santra2025,Matsuda2026,Hengstenberg2026,Deneris2026,TirritoDoped2026}. While magic bounds the non-Clifford resources required for state preparation on a quantum computer~\cite{LeoneBittel2024,Beverland2020}, non-Gaussianity quantifies the limitations of a Gaussian description~\cite{Hebenstreit2019,DiasKoenig2024,Paviglianiti2026}. We study whether correlations beyond a Slater determinant also raise the bound on non-Clifford resources set by $M_2$.

The Hubbard dimer is the simplest example. Its ground state is a stabilizer state both without interaction and in the limit of strong interaction. Ref.~\cite{Zavatti2026} found that its SREs vanish in these limits and peak at intermediate interaction strength, and they associated the peak with the onset of localization. The non-Gaussianity of the dimer, in contrast, increases monotonically and is largest in the strong-interaction limit, where the magic is zero. In longer chains the limiting states are no longer stabilizer states. The question is then how the interaction modifies magic that is already present, as charge fluctuations are suppressed.

The half-filled Hubbard chain provides a particularly suitable setting to investigate this question. Its exact solution shows that, in the thermodynamic limit, any repulsive interaction $U>0$ opens a charge gap while the spin sector remains gapless~\cite{LiebWu1968,Schulz1990}. At weak coupling, however, the charge gap is exponentially small and the corresponding correlation length can greatly exceed the system sizes accessible to numerical simulations. As $U/t$ increases, charge fluctuations are progressively suppressed and local magnetic moments develop. In the strong-coupling limit, virtual hopping gives rise to an antiferromagnetic exchange interaction between neighboring spins. The crossover from itinerant electrons to localized spins thus takes place entirely within the Mott insulating phase. It allows us to investigate how the suppression of charge fluctuations and the development of spin correlations affect magic and non-Gaussianity.

We compute the ground-state magic across this crossover and compare it with the non-Gaussianity. For short chains we sum over all Pauli strings exactly, and for longer chains we use Pauli sampling of matrix-product states. In the qubit representation the model is a ladder of two XX chains coupled by Ising rungs. At $U=0$ the ground state is a product of two XX-chain ground states, so a finite chain has magic before any interaction is switched on. At strong interaction every site is singly occupied, and the ground state is the Heisenberg-chain ground state in a local Clifford encoding. These two limits explain why the chain differs from the dimer, and we use them as reference points throughout. We find that the interaction adds little magic to the free state, removes a large amount when the charge freezes, and makes the state steadily less Gaussian. 

Section~\ref{sec:model} introduces the model, the qubit representation, and the measures. Section~\ref{sec:limits} derives the two limits and explains why the dimer is special. Section~\ref{sec:budget} quantifies the magic that the interaction adds and removes and compares it with the non-Gaussianity. Section~\ref{sec:spectrum} analyzes the distribution of Pauli expectation values. Section~\ref{sec:conclusions} contains our conclusions. Technical details and supplementary results are collected in the appendices.

\section{Model, qubit representation, and measures}
\label{sec:model}

We consider the Hubbard chain~\cite{Hubbard1963} with open boundaries, written in its particle-hole (PH) symmetric form,
\begin{align}
H ={}& -t \sum_{i=1}^{L-1}\sum_{\sigma}
\left(c^\dagger_{i\sigma}c_{i+1\sigma}+\mathrm{H.c.}\right)
\nonumber\\
&+U\sum_{i=1}^{L}n_{i\uparrow}n_{i\downarrow}
-\frac{U}{2}\sum_{i,\sigma}n_{i\sigma},
\label{eq:H}
\end{align}
at half filling, $N_\uparrow=N_\downarrow=L/2$, with $L$ even. The ratio $U/t$ measures the interaction strength. The double occupancy $d_i=\langle n_{i\uparrow}n_{i\downarrow}\rangle$ measures the local charge fluctuations. With $n_i=n_{i\uparrow}+n_{i\downarrow}$ and $\langle n_i\rangle=1$, the variance of the site occupation is $\langle n_i^2\rangle-\langle n_i\rangle^2=2d_i$. In the free state $d_i=1/4$. At strong interaction $d_i$ vanishes as $(t/U)^2$, and the remaining spins are coupled by the exchange $J=4t^2/U$. On an open chain $d_i$ depends on the site. We write $\bar d=L^{-1}\sum_i d_i$ for its average and keep $d$ for a given site or for the homogeneous thermodynamic limit.

\emph{Qubit representation.}
We use site orbitals throughout. We order the $2L$ modes as $(1,\uparrow),(1,\downarrow),\ldots,(L,\uparrow),(L,\downarrow)$, which we call the site ordering, and map them to $n=2L$ qubits with the Jordan--Wigner (JW) transformation. Each site then has the local basis $(\ket{0},\ket{\uparrow},\ket{\downarrow},\ket{\uparrow\downarrow})=(\ket{00},\ket{10},\ket{01},\ket{11})$.

The results for the full chain do not depend on this particular encoding. For a fixed set of modes, the JW transformation and any other encoding that represents Majorana operators by Pauli strings on $n$ qubits map Majorana monomials one to one onto Pauli strings, up to phases~\cite{BettaqueSwingle2025}. The set of squared Pauli expectation values of the full chain is then the same, and so are its SREs. In particular, they do not change when the modes are reordered.

The choice of orbitals, in contrast, does change the SREs. In the basis of hopping eigenmodes the free ground state is a single occupation-number state and has zero magic. We choose site orbitals because they are the natural basis for lattice quantum simulation~\cite{AbramsLloyd1997,Wecker2015,Jiang2018,Kivlichan2020,Campbell2022} and for the description of local moments. Every statement about magic in this paper refers to site orbitals.

We show results for $U\geq0$ only. The partial PH transformation $c_{i\downarrow}\to(-1)^i c^\dagger_{i\downarrow}$ maps $U$ to $-U$ up to an additive constant~\cite{Deguchi2000,LiebWu2003} and leaves the entropic measures defined below unchanged, because it is both a Clifford and a Gaussian operation.

\emph{Stabilizer entropies.}
Let $\ket{\psi}$ be a pure state of $n$ qubits and let $P$ run over the $4^n$ Hermitian Pauli strings, $P\in\mathcal{P}_n=\{I,X,Y,Z\}^{\otimes n}$. The squared expectation values $\langle P\rangle^2$ sum to $2^n$, so that $\Xi_P=\langle P\rangle^2/2^n$ is a probability distribution over strings. We call $\Xi_P$ the weight of the string $P$ and refer to the distribution as the Pauli spectrum of the state~\cite{Beverland2020,TurkeshiPauli2025}. The SREs are the R\'enyi entropies of this distribution, shifted so that they vanish for stabilizer states~\cite{Leone2022},
\begin{equation}
M_\alpha
=\frac{1}{1-\alpha}
\ln\sum_{P\in\mathcal{P}_n}\Xi_P^\alpha-n\ln2.
\label{eq:Malpha}
\end{equation}
They are nonnegative, vanish only for stabilizer states, are invariant under Clifford unitaries, and are additive for product states. For integer $\alpha\geq2$ they are magic monotones for pure states, whereas for $\alpha<2$ monotonicity fails~\cite{Haug2023quantum,LeoneBittel2024}.

We use three quantities derived from the Pauli spectrum. With $X_P=-\ln\langle P\rangle^2$ and $\mathbb{E}_{\Xi}[f(P)]=\sum_{P}\Xi_P f(P)$,
\begin{equation}
M_2=-\ln\mathbb{E}_{\Xi}\big[e^{-X_P}\big],
\qquad
M_1=\mathbb{E}_{\Xi}\big[X_P\big],
\label{eq:moments}
\end{equation}
and the magic capacity~\cite{TarabungaHaug2025} is the variance
\begin{equation}
C_M=\operatorname{Var}_{\Xi}\big(X_P\big).
\label{eq:CM}
\end{equation}
The $M_2$ can also be written as $M_2=-\ln\Pi_2$, with $\Pi_2=2^{-n}\sum_P\langle P\rangle^4$. It is a monotone, and every statement about magic as a resource in this paper is based on it. The shifted Shannon entropy $M_1$ and the capacity $C_M$ are the mean and the variance of $X_P$, and we use them to describe the shape of the Pauli spectrum. They can respond to a change of the spectrum differently from $M_2$. The 2-SRE is dominated by the strings with large $\langle P\rangle^2$, whereas $M_1$ averages the logarithm of $\langle P\rangle^2$ over all strings. Jensen's inequality gives $M_2\leq M_1$. Like the SREs, the capacity is Clifford invariant, additive, and zero for stabilizer states. It also sets the statistical error of a sampling estimate of $M_1$: with $K$ independent strings, the variance of the sample mean is $C_M/K$. It does not determine the error of the $M_2$ estimate, which we discuss in Appendix~\ref{app:sampling}.

We write $m_\alpha=M_\alpha/(2L)$ for the density per qubit. Logarithms are natural, so entropies are in nats and $C_M$ in nats squared. 

\emph{Non-Gaussianity.}
Let $\rho$ be a pure state with fixed particle number and one-body correlation matrix $\gamma_{mn}=\langle c^\dagger_m c_n\rangle$, and let $\sigma_G$ be the fermionic Gaussian state with the same $\gamma$. The non-Gaussianity of $\rho$ is its relative entropy with respect to $\sigma_G$~\cite{Sierant2025,Stornati2026}, also called nonfreeness~\cite{GottliebMauser2007,GottliebMauser2005}. For a pure state it equals the entropy of $\sigma_G$,
\begin{align}
M_G&\equiv S(\rho\|\sigma_G)=S(\sigma_G)
\nonumber\\
&=-\sum_{k=1}^{2L}
\big[\nu_k\ln\nu_k+(1{-}\nu_k)\ln(1{-}\nu_k)\big],
\label{eq:MG}
\end{align}
where the $\nu_k$ are the eigenvalues of $\gamma$, that is, the natural-orbital occupations. $M_G$ vanishes only for Slater determinants, is at most $2L\ln2$, and does not depend on the encoding or on the single-particle basis.

\emph{Numerical methods.}
For $L\leq8$ we diagonalize Eq.~\eqref{eq:H} in the $(N_\uparrow,N_\downarrow)$ sector and sum over all Pauli strings with a fast Walsh--Hadamard transform~\cite{Sierant2026statevec,HuangFWHT2026,XiaoRyu2026}. For $M_2$ alone, lattice and spin symmetries extend the exact sums to $L=10$ on open chains and $L=12$ on closed rings. For longer chains, up to $L=32$, we compute the ground state as a matrix-product state (MPS) with the density-matrix renormalization group (DMRG)~\cite{White1992,Schollwock2011,Orus2014}, using TeNPy~\cite{tenpy}, and draw independent strings from $\Xi$ by perfect Pauli sampling~\cite{LamiCollura2023}. The sample mean of $\langle P\rangle^2$ estimates $\Pi_2$ and hence $M_2$, and the sample mean and variance of $X_P$ estimate $M_1$ and $C_M$. For $M_1$ and $C_M$ we extend the open-chain calculations to $L=64$. The added magic $\Delta M_2^+$ defined in Sec.~\ref{sec:budget} is a small difference between two values of $M_2$ and needs a higher precision. For open chains with $L\ge12$ and closed rings with $L\ge16$ we obtain it from separate runs with importance sampling, which lowers the statistical error. Appendix~\ref{app:sampling} describes the numerical methods, Appendix~\ref{app:convergence} gives the simulation parameters and convergence checks, and Appendix~\ref{app:scaling} details the peak fits and finite-size analysis.

\section{Two exact limits}
\label{sec:limits}

\begin{figure}[tbp]
\centering
\includegraphics[width=\linewidth]{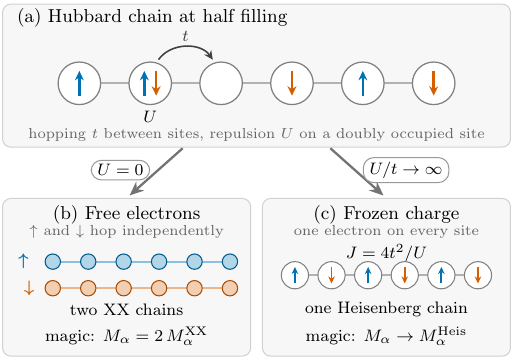}
\caption{The Hubbard chain and its two exact limits. (a) Half-filled chain with hopping $t$ and on-site repulsion $U$. (b) At $U=0$ the spin-up and spin-down electrons form two independent XX chains, and the SREs are $M_\alpha=2M_\alpha^{\mathrm{XX}}$, Eq.~\eqref{eq:freelimit}. (c) For $U/t\to\infty$ every site is singly occupied, and the chain reduces to a Heisenberg chain with exchange $J=4t^2/U$, stored in the qubits by the dual-rail map $\ket{\uparrow}=\ket{10}$, $\ket{\downarrow}=\ket{01}$. At fixed $L$ the SREs tend to $M_\alpha^{\mathrm{Heis}}$, Eq.~\eqref{eq:heislimit}.}
\label{fig:schematic}
\end{figure}

Since the SREs of the full chain do not depend on the ordering of the modes, we can place all up-spin modes before all down-spin modes. The JW strings then cancel in the nearest-neighbor hopping, and Eq.~\eqref{eq:H} becomes a ladder of two XX chains coupled by Ising rungs~\cite{Shastry1986,Essler2005},
\begin{align}
H ={}& \sum_{\sigma}H_{XX}^{\sigma}
+\frac{U}{4}\sum_{i=1}^{L}Z_{i\uparrow}Z_{i\downarrow}
-\frac{UL}{4},
\nonumber\\
H_{XX}^{\sigma} ={}& -\frac{t}{2}\sum_{i=1}^{L-1}
\big(X_{i\sigma}X_{i+1\sigma}+Y_{i\sigma}Y_{i+1\sigma}\big).
\label{eq:ladder}
\end{align}
Each leg describes one spin species, and the rung at site $i$ couples the two qubits of that site. At $U=0$ the legs are independent. At strong repulsion every rung is forced into the singly occupied sector. In both limits the SREs of the Hubbard chain reduce exactly to those of a known spin chain, as illustrated in Fig.~\ref{fig:schematic}.

At $U=0$ the ground state is the product of two copies of the XX ground state at zero magnetization. The SREs and the capacity are additive, so
\begin{align}
M_\alpha(L,U{=}0)&=2\,M_\alpha^{\mathrm{XX}}(L),
\nonumber\\
C_M(L,U{=}0)&=2\,C_M^{\mathrm{XX}}(L).
\label{eq:freelimit}
\end{align}
 The two legs are the Fermi seas of the up and down electrons. Their magic is present without any interaction and comes from describing a Fermi sea in site orbitals instead of its occupied eigenmodes. The exact result for the XX chain~\cite{RamirezTrino2025} gives $m_2(U{=}0)\to1-\ln2\simeq0.307$ nats per qubit in the thermodynamic limit.

For $U/t\to\infty$ the rung term enforces $Z_{i\uparrow}Z_{i\downarrow}=-1$, which restricts each site to the singly occupied states $\ket{\uparrow}=\ket{10}$ and $\ket{\downarrow}=\ket{01}$. Second-order hopping gives the antiferromagnetic Heisenberg chain with exchange $J=4t^2/U$~\cite{MacDonald1988}. When the limit is taken at fixed $L$, the Hubbard ground state tends to the Heisenberg ground state $\ket{\phi}$, which has nonzero magic for $L\ge4$~\cite{TarabungaHaug2025,Viscardi2026}.

In this limit each site holds one electron, and the spin configuration $\ket{\sigma_1\ldots\sigma_L}$ stands for the Fock state $c^\dagger_{1\sigma_1}\cdots c^\dagger_{L\sigma_L}\ket{0}$. These operators are already in the site ordering, so the JW transformation gives a single basis state without a sign. The Hubbard state is thus $\ket{\phi}$ with each spin stored in two qubits, $\ket{\uparrow}\mapsto\ket{10}$ and $\ket{\downarrow}\mapsto\ket{01}$ (dual-rail map). A Clifford circuit implements this map,
\begin{equation}
	\ket{\phi_{\mathrm{dr}}}
	=\prod_{i=1}^{L}
	X_{i\uparrow}\,\mathrm{CNOT}_{i\downarrow\to i\uparrow}
	\big(\ket{\phi}\otimes\ket{0}^{\otimes L}\big),
	\label{eq:dualrail}
\end{equation}
where the down-mode qubits store $\ket{\phi}$, with $\uparrow$ as $0$ and $\downarrow$ as $1$, and the up-mode qubits start in $\ket{0}$. Clifford unitaries and stabilizer ancillas do not change the distribution of $X_P$. Hence, at fixed $L$,
\begin{align}
\lim_{U\to\infty}M_\alpha(L,U)
&=M_\alpha^{\mathrm{Heis}}(L),
\nonumber\\
\lim_{U\to\infty}C_M(L,U)
&=C_M^{\mathrm{Heis}}(L).
\label{eq:heislimit}
\end{align}

\begin{figure}[tbp]
\centering
\includegraphics[width=\linewidth]{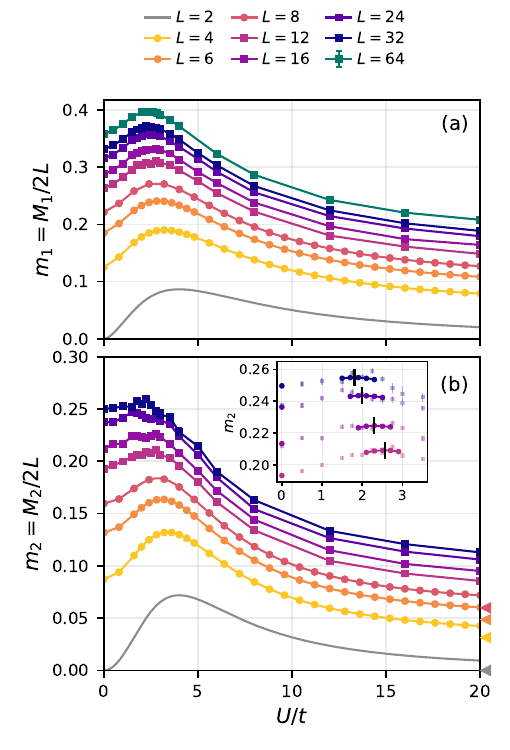}
\caption{Magic densities (a) $m_1$ and (b) $m_2$ in open chains. The main panels show exact Pauli sums for $L\le8$ (circles and the gray curve for $L=2$) and perfect sampling of DMRG states for $L\ge12$ (squares). The inset in (b) compares the same squares (pale) with importance sampling (dark circles) for $12\le L\le32$. The curves are cubic fits in $\ln(U/t)$, and black ticks mark the fitted maxima. Error bars show sampling uncertainties. Triangles at the right edge mark the exact Heisenberg limits for $L=2$--$8$ of Eq.~\eqref{eq:heislimit}.}
\label{fig:density}
\end{figure}

For $L=2$ the free state is a product of two Bell pairs, and the Heisenberg ground state is a singlet, and both are stabilizer states. At intermediate interaction strength the exact result is
\begin{equation}
M_2(u)=-\ln\big(1-u+u^2\big),
\qquad
u=\frac{16t^2}{U^2+16t^2},
\label{eq:M2dimer}
\end{equation}
which we derive in Appendix~\ref{app:dimer} from the two-level form of the ground state. Its maximum $M_2=\ln\tfrac43$ is reached at $U/t=4$~\cite{Zavatti2026}. For $L\ge4$ both limits have magic that grows in proportion to $L$. Figure~\ref{fig:density} shows that a maximum is present in the chains we study, on top of a large free-state background. 

\section{Interaction-induced changes in magic and non-Gaussianity}
\label{sec:budget}

Repulsion has two effects on the magic of the half-filled chain that differ markedly in scale. At intermediate coupling, the ground state gains a small amount of $M_2$ over the free Fermi sea. At strong coupling, the suppression of charge fluctuations removes more than half of the free-state magic in our thermodynamic estimate. The fermionic non-Gaussianity increases throughout this crossover and reaches its maximum when the charge freezes.

\subsection{Enhancement of magic at intermediate coupling}

In the dimer the entire peak in $M_2$ comes from the interaction. In longer chains the peak sits on an extensive background that itself has appreciable finite-size corrections. Each of the two open XX chains contributes a correction of $-\tfrac12\ln L$~\cite{RamirezTrino2025}, giving $M_2(0)=2L(1-\ln2)-\ln L+O(1)$. To determine whether the peak survives in the magic density, we subtract the free value at the same size and define the peak excess
\[
\Delta M_2^+(L)=M_2(U^\star)-M_2(0),
\]
where $U^\star$ maximizes $M_2$ at fixed $L$.

\begin{figure}[tbp]
\centering
\includegraphics[width=\linewidth]{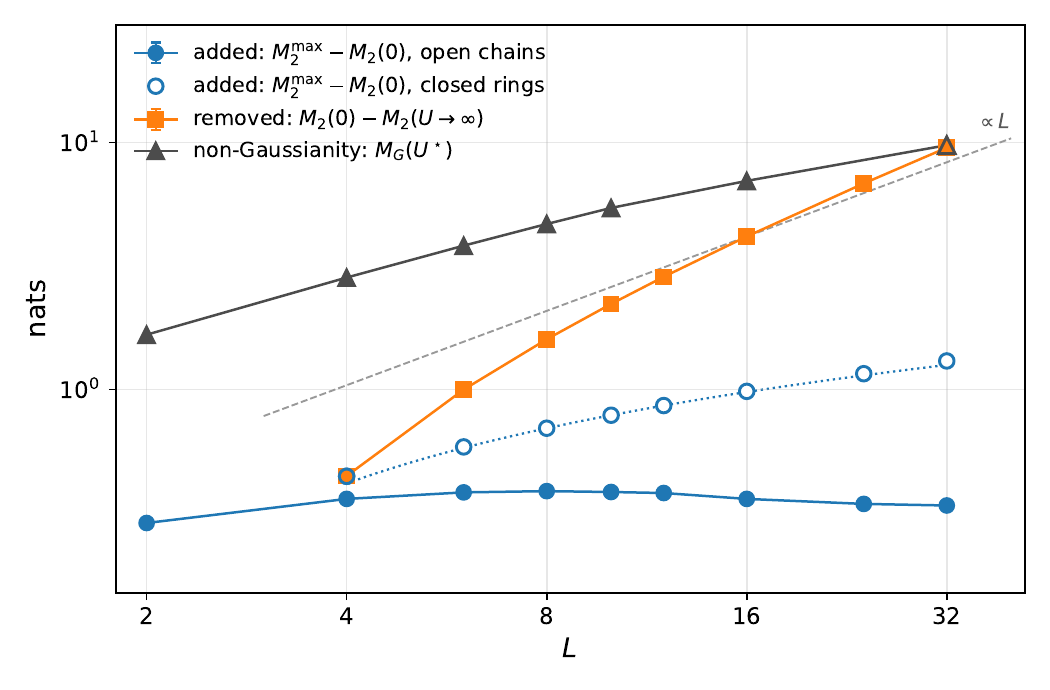}
\caption{Size dependence of the changes in magic and of $M_G(U^\star)$ on logarithmic axes. Filled and open circles show $\Delta M_2^+$ for open chains and rings, respectively. The dotted curve shows the logarithmic fit to rings with $L=8,10,12$ (Appendix~\ref{app:scaling}). Squares show the loss $\Delta M_2^-$ in the spin limit [Eq.~\eqref{eq:strong_loss}] for open chains with $L\ge4$. Triangles give $M_G(U^\star)$ for open chains (unavailable for $L=12,24$). The dashed line indicates linear growth with $L$. Sampling errors are smaller than the symbols.}
\label{fig:budget}
\end{figure}

On open chains, the excess magic remains approximately independent of system size, varying between $0.3$ and $0.4$ nats for $6\leq L\leq32$, as can be seen in Fig.~\ref{fig:budget} and Table~\ref{tab:densities}. This behavior suggests that the interaction-induced enhancement is subextensive. A nearly constant gain distributed over $2L$ qubits accounts for the flattening of the peak in $m_2$ observed in Fig.~\ref{fig:density}(b).

\begin{table}[tb]
\begin{ruledtabular}
\begin{tabular}{lcccc}
 & \multicolumn{3}{c}{Open chain} & Ring \\
$L$ & $m_2(0)$ & $U^\star/t$ & $\Delta M_2^{+}$ & $\Delta M_2^{+}$ \\
\colrule
2  & 0          & 4         & 0.288    & --      \\
4  & 0.0872     & 3.375     & 0.360    & 0.445   \\
6  & 0.1318     & 3.059     & 0.383    & 0.585   \\
8  & 0.1596     & 2.846     & 0.387    & 0.696   \\
10 & 0.1789     & 2.684     & 0.384    & 0.786   \\
12 & 0.1932(1)  & 2.56(4)   & 0.381(3) & 0.860   \\
16 & 0.2133(1)  & 2.28(4)   & 0.360(3) & 0.98(1) \\
24 & 0.2363(1)  & 1.99(4)   & 0.344(4) & 1.16(1) \\
32 & 0.2496(1)  & 1.81(3)   & 0.339(4) & 1.30(2) \\
\end{tabular}
\end{ruledtabular}
\caption{Free magic density $m_2(0)$ in nats per qubit and peak position $U^\star/t$ for open chains, and peak excess $\Delta M_2^+$ in nats for both geometries. We use exact Pauli sums through $L=10$ for open chains and $L=12$ for rings. Larger sizes use importance sampling (Appendix~\ref{app:sampling}) and the fits described in Appendix~\ref{app:scaling}. Parentheses give uncertainties in the last digits.}
\label{tab:densities}
\end{table}

Closing the chain into a ring changes the size dependence of the excess. For rings with a closed shell at $U=0$, $\Delta M_2^+$ grows approximately logarithmically over the sizes studied, as shown by the open circles in Fig.~\ref{fig:budget}. A fit to the exact ring results for $L=8,10,12$ gives $\Delta M_2^+\simeq0.40\ln L-0.14$ and predicts $1.26$ nats at $L=32$, close to the sampled $1.30(2)$ nats (Appendix~\ref{app:scaling}). At $L=32$ the gain is nearly four times as large as on the open chain. Even so, the relative enhancement $\Delta M_2^+/M_2(0)$ decreases with size in both geometries.

The peak shifts toward weaker coupling as $L$ increases in both geometries. If the peak occurs at a fixed ratio of system size to correlation length, as in finite-size crossovers~\cite{Khasseh2026}, the exponential growth of the charge correlation length at weak coupling could explain this drift. The available sizes do not establish such a relation.

To separate the boundary dependence from the drift of the peak, we also compare the two geometries at fixed $U/t=2.1$. As $L$ increases from $16$ to $32$, $M_2(U)-M_2(0)$ grows on rings and decreases on open chains (Appendix~\ref{app:scaling}). A bulk contribution would give the same leading change per site in both geometries. The opposite trends suggest that subleading terms, which can include constants and logarithms in critical chains~\cite{Hoshino2026,RamirezTrino2025}, remain important at these sizes. We cannot exclude a small extensive contribution to the peak excess.

\subsection{Extensive suppression of magic at strong coupling}

Beyond the peak, $m_2$ falls below its free value, as seen in Fig.~\ref{fig:density}(b). The origin of the extensive loss becomes clear in the limit of single occupancy. Once the occupation of one spin mode is known, the occupation of the other is fixed. The local Clifford circuit of Sec.~\ref{sec:limits} then disentangles one qubit per site, leaving a single Heisenberg chain to carry all the magic. The free state carries the magic of two independent XX chains. Defining the loss as $\Delta M_2^-(L)=M_2(0)-\lim_{U\to\infty}M_2(U)$, we obtain from Eqs.~\eqref{eq:freelimit} and~\eqref{eq:heislimit}
\begin{equation}
\Delta M_2^{-}(L)=2M_2^{\mathrm{XX}}(L)-M_2^{\mathrm{Heis}}(L).
\label{eq:strong_loss}
\end{equation}

The thermodynamic loss per site is $2(1-\ln2)-s_2^{\mathrm{Heis}}$, where $s_2^{\mathrm{Heis}}=\lim_{L\to\infty}M_2^{\mathrm{Heis}}(L)/L$. Extrapolating open chains with $8\le L\le32$ gives $s_2^{\mathrm{Heis}}\simeq0.25$--$0.27$. We therefore estimate that freezing the charge removes $0.34$--$0.36$ nats per site, or $56\%$--$59\%$ of the free value. The range reflects the dependence on the assumed finite-size corrections (Appendix~\ref{app:scaling}). For closed rings, we find a similar size dependence of the magic loss, with small quantitative differences at finite sizes. For clarity, Fig.~\ref{fig:budget} shows only the open-chain results.

Thus the peak enhancement appears subextensive over the sizes studied, whereas freezing the charge removes a finite fraction of the free-state magic density.

\subsection{Contrasting behavior of magic and non-Gaussianity}

The suppression of double occupancy already takes the ground state outside the set of Slater determinants at arbitrarily weak repulsion. For a determinant with fixed $N_\uparrow$ and $N_\downarrow$, the occupations of opposite spins factorize, giving $d_i=\langle n_{i\uparrow}\rangle\langle n_{i\downarrow}\rangle$. Particle-hole and spin symmetry would then imply $d_i=1/4$ at every site, whereas $\bar d<1/4$ for every $U>0$ (Appendix~\ref{app:docc}).

\begin{figure}[tbp]
\centering
\includegraphics[width=\linewidth]{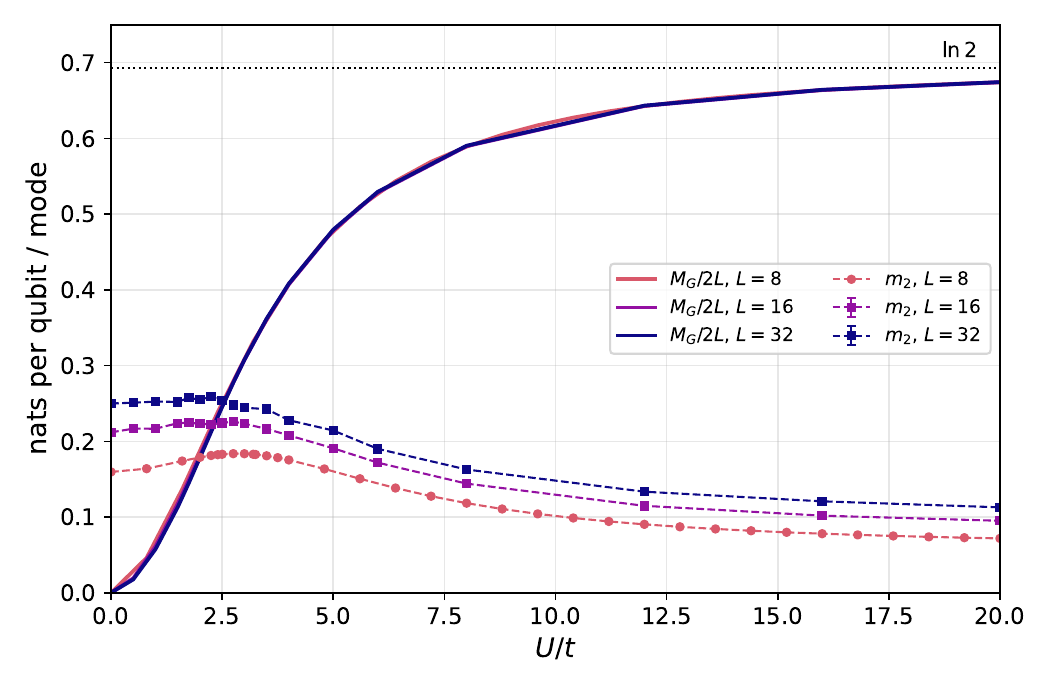}
\caption{Magic density $m_2$ (symbols) and fermionic non-Gaussianity per mode $M_G/2L$ (solid lines) for $L=8$ (exact) and $L=16$ and $32$ (DMRG). $M_G$ vanishes at $U=0$ and tends to $\ln2$ per mode (dotted line) in the spin limit. The $L=32$ DMRG value at $U=0$, $M_G/2L = 1.4\times10^{-4}$, is a truncation effect; it drops to $1.1\times10^{-5}$ at bond dimension $192$.}
\label{fig:nongauss}
\end{figure}

In Fig.~\ref{fig:nongauss} we show the non-Gaussianity  $M_G$ as a function of the interaction strength, growing continuously from zero and increasing monotonically for every size studied. At the peak of $M_2$ on the $32$-site open chain, $M_G$ already reaches about one fifth of its upper bound, while $M_2$ exceeds its free value by only $2.1\%$, as the comparison in Fig.~\ref{fig:budget} shows. Beyond the peak, the two measures evolve in opposite directions.

The same constraint that reduces qubit magic maximizes fermionic non-Gaussianity. In the singly occupied subspace, moving an electron from one site to another creates a hole and a doubly occupied site. The resulting state is orthogonal to the ground state, so all intersite one-body correlations vanish. Spin symmetry then gives $\gamma_{ij,\sigma}=\delta_{ij}/2$. Every natural orbital has occupation $1/2$, and $M_G$ reaches its upper bound of $2L\ln2$ even though the local moments retain antiferromagnetic correlations.

\begin{figure}
\centering
\includegraphics[width=\linewidth]{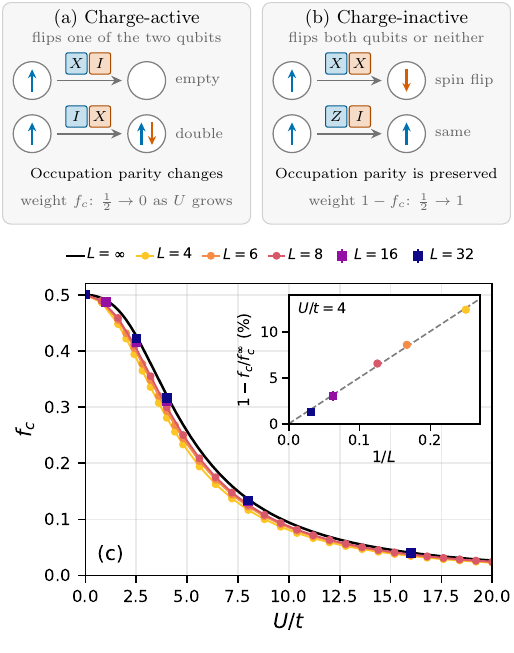}
\caption{Charge content of the Pauli spectrum. (a), (b) Action of a Pauli string on a singly occupied site, shown for spin up and up to a sign. The two squares are the Pauli operators on the up and down qubits. (c) Mean fraction $f_c$ of charge-active sites from exact sums (circles, $L=4$, $6$, and $8$) and perfect sampling (squares, $L=16$ and $32$). The black line is the thermodynamic limit of Eq.~\eqref{eq:fc_docc}. Inset: relative deficit $1-f_c/f_c^{\infty}$ from the thermodynamic value $f_c^{\infty}$ at $U/t=4$ against $1/L$, with a fit through the origin.}
\label{fig:weight}
\end{figure}

\section{Reorganization of the Pauli spectrum}
\label{sec:spectrum}
To understand the microscopic origin of the interaction-induced changes in magic, we examine how the probability distribution \(\Xi_P\) over Pauli strings evolves with increasing \(U\). In particular, we investigate which strings lose statistical weight as charge fluctuations are suppressed and how this redistribution affects the width of the Pauli spectrum.

In the limit of single occupancy, a Pauli string that changes the occupation parity of even one site takes the ground state outside the singly occupied subspace. Its expectation value therefore vanishes. At finite repulsion, empty and doubly occupied sites are present in the ground state. The total weight of strings that change the parity of a given site then provides a microscopic measure of local charge fluctuations.

The occupation parity of site $i$ is $Q_i=(-1)^{n_i}=(1-2n_{i\uparrow})(1-2n_{i\downarrow})$, or $Q_i=Z_{i\uparrow}Z_{i\downarrow}$ in the JW representation. It equals $-1$ for single occupancy and $+1$ for an empty or doubly occupied site.

A Pauli string changes this parity if it flips exactly one of the two modes of the site, that is, if it has an $X$ or a $Y$ on exactly one of the two qubits. We call such a string charge-active at site $i$, and a string that commutes with $Q_i$ is charge-inactive at site $i$. 
Strings that are charge-inactive at every site preserve the singly occupied subspace, where they act as spin operators. Away from single occupancy they can also act between the empty and the doubly occupied state of a site, so they are not purely spin operators.

\begin{figure}[tbp]
\centering
\includegraphics[width=\linewidth]{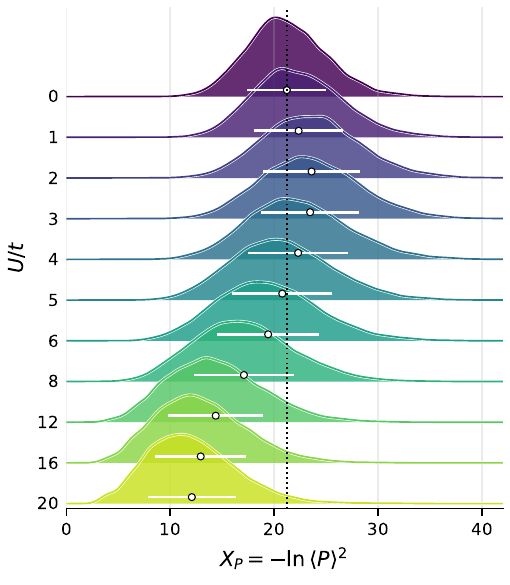}
\caption{Distribution of $X_P=-\ln\langle P\rangle^2$ under $\Xi$ for $L=32$, from $U=0$ (top) to $U=20t$ (bottom). The curves are kernel density estimates from the $16\,000$ strings sampled at each value of $U/t$, all on the same vertical scale. The circles mark the mean, $M_1$, and the white bars extend one standard deviation, $\sqrt{C_M}$, to each side. The dotted line is the mean at $U=0$.}
\label{fig:spectrum}
\end{figure}

\begin{figure*}[tb]
\centering
\includegraphics[width=0.86\textwidth]{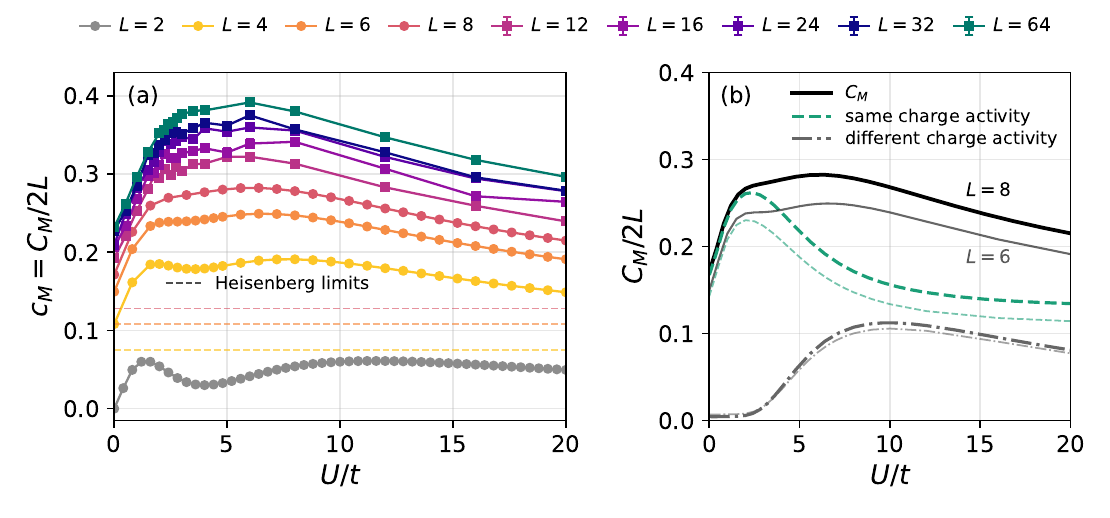}
\caption{Width of the Pauli spectrum. (a) Magic capacity per qubit, $C_M/2L$, from exact sums ($L\le8$, circles) and perfect sampling ($L\ge12$, squares). Dashed horizontal lines are the Heisenberg limits for $L=4$, $6$, and $8$. Error bars show sampling errors, estimated from the fourth central moment at $L=64$ and with a normal approximation for $12\le L\le32$ (Appendix~\ref{app:convergence}). (b) Exact decomposition of the capacity per qubit, Eq.~\eqref{eq:capacity_sectors}, for $L=8$ (thick lines) and $L=6$ (thin lines), into the spread among strings with the same number of charge-active sites (same charge activity) and the spread between the mean values for different numbers (different charge activity).}
\label{fig:capacity}
\end{figure*}

The number of Pauli strings that are charge-active at a given site is independent of $U$, but their statistical weight depends on the ground state. We define $f_{c,i}$ as the probability that a string drawn from $\Xi$ is charge-active at site $i$. Averaging over sites gives the expected fraction $f_c$ of charge-active sites in a sampled string. For a pure state the orthogonality of Pauli strings gives
\begin{align}
f_{c,i}&=\sum_{P:\,\{P,Q_i\}=0}\Xi_P
       =\frac{1-\langle Q_i\rangle^2}{2},\nonumber\\
f_c&=\frac1L\sum_i f_{c,i}
    =\frac1L\sum_i\big(4d_i-8d_i^2\big),
\label{eq:fc_docc}
\end{align}
where the second line uses $\langle Q_i\rangle=4d_i-1$ at half filling (Appendix~\ref{app:fc}). Since $Q_i^2=1$, the charge-active weight can equivalently be written as $f_{c,i}=\operatorname{Var}_{\psi}(Q_i)/2$. Thus, the weight of Pauli strings that change the local occupation parity is directly determined by the fluctuations of that parity in the ground state. On an open chain the nonlinear function of $d_i$ must be evaluated site by site before averaging. At $U=0$, $d_i=1/4$ gives $f_c=1/2$ exactly. At strong interaction $f_c$ vanishes as $(t/U)^2$, with a coefficient set by the Heisenberg energy. For an infinite chain, where all sites are equivalent, $d=4\ln2\,(t/U)^2+O((t/U)^4)$ gives
\begin{equation}
f_c=16\ln2\,(t/U)^2+O((t/U)^4).
\label{eq:fc_bulk}
\end{equation}
Figure~\ref{fig:weight}(c) compares $f_c$ on open chains with the bulk value $4d-8d^2$ obtained from the Lieb--Wu double occupancy (see Eq.~\eqref{eq:docc}). At $U/t=4$, the relative deficit decreases approximately as $1/L$, consistent with a contribution from the open ends, as shown in the inset of Fig.~\ref{fig:weight}(c).

Equation~\eqref{eq:fc_docc} has a simple interpretation. A string drawn from $\Xi$ flips any given mode with probability exactly one half, at every interaction strength (Appendix~\ref{app:fc}). What changes with $U$ is the correlation between the flips of the two modes of a site. As charge fluctuations are suppressed, the flips become paired: a string tends to flip both modes of a site or neither.

Equation~\eqref{eq:fc_docc} fixes the mean $f_c$ but does not say how the expectation values are distributed among strings of the same activity and between strings of different activity, which we examine next. Resolving a Pauli spectrum by a property of its strings has also proved useful for random Gaussian states, where the strings are classified by their Majorana weight~\cite{Turkeshi2026}.

Figure~\ref{fig:spectrum} shows the sampled distribution of $X_P$ at $L=32$. As $U$ increases from zero, the distribution broadens and its mean $M_1$ moves to larger $X_P$, that is, to smaller expectation values. At strong interaction it moves to smaller $X_P$, well below its position in the free state.

The magic capacity $C_M$ is the variance of $X_P$. As shown in Fig.~\ref{fig:capacity}(a), for $4\le L\le64$, the capacity per qubit has a broad maximum at intermediate coupling, around $U/t=4$--$8$.

The classification by charge activity separates two contributions to this width. Let $k(P)$ be the number of sites at which the string $P$ is charge-active. The law of total variance gives
\begin{equation}
C_M=\mathbb{E}_k\!\left[\operatorname{Var}(X_P\mid k)\right]
+\operatorname{Var}_k\!\left(\mathbb{E}[X_P\mid k]\right).
\label{eq:capacity_sectors}
\end{equation}
The first term measures the variance among strings with the same number $k$ of charge-active sites. The second measures how much the mean of $X_P$ varies between groups with different $k$.

The exact decomposition for $L\le8$, shown in Fig.~\ref{fig:capacity}(b), reveals two competing trends. At weak coupling, the spectrum broadens primarily because the variance within each group increases on average. As repulsion grows, this contribution decreases, while the separation between group means becomes increasingly important. At $L=8$ the second term accounts for $2.5\%$ of the capacity in the free state and $32\%$ at the capacity maximum. On these short chains, the growing separation between groups thus partly offsets the narrowing within them.

\section{Conclusions}
\label{sec:conclusions}

We have compared fermionic non-Gaussianity and qubit magic in the ground state of the half-filled Hubbard chain. In site orbitals the free ground state is Gaussian and has extensive magic, with the SREs of two independent XX chains. As the repulsion suppresses charge fluctuations, the ground state approaches a Clifford encoding of a single antiferromagnetic Heisenberg chain. We estimate that this removes between $56\%$ and $59\%$ of the free $M_2$ in the thermodynamic limit. The constraint of single occupancy thus maximizes the fermionic non-Gaussianity while removing an extensive amount of qubit magic.

The increase of $M_2$ at intermediate interaction strength is much smaller than its decrease at strong interaction. On open chains of $6$ to $32$ sites the maximal excess of $M_2$ over its free value remains between $0.3$ and $0.4$ nats, whereas the free value is extensive. The pronounced maximum of the Hubbard dimer therefore becomes a shallow maximum of the magic density in longer chains. On closed rings the excess is larger and grows approximately logarithmically with the length, reaching $1.3$ nats at $L=32$. At this size the excess amounts to $2.1\%$ of the free value on open chains and $7\%$ on rings. The difference between the two geometries suggests that the excess is a subleading contribution to $M_2$ that depends on the boundary conditions, although the sizes studied do not exclude a small extensive contribution. The fermionic non-Gaussianity, in contrast, increases monotonically with the interaction strength at every size.

The interaction also reorganizes the Pauli spectrum. We have classified Pauli strings by their action on the occupation parity of each site, calling a string charge-active at the sites where it changes this parity. The mean fraction $f_c$ of charge-active sites is fixed exactly by the local double occupancies, which connects the structure of the Pauli spectrum to a standard observable of correlated electrons. In the thermodynamic limit this relation gives $f_c\simeq16\ln2\,(t/U)^2$ at strong interaction. The reorganization is visible in the Shannon entropy and in the magic capacity. At $L=64$ the maximum sampled Shannon entropy density remains about $11\%$ above its free value, and the capacity per qubit has a broad maximum at intermediate interaction strength. The exact decomposition of the capacity for $L\le8$ shows that, after an initial rise, the variance among strings with the same number of charge-active sites decreases, while the share due to differences between the mean values for different numbers grows, from $2.5\%$ at $U=0$ to $32\%$ at the maximum of the capacity for $L=8$.

For digital quantum simulation in site orbitals, the lower bound on non-Clifford state-preparation resources that follows from $M_2$ rises only slightly above its free value and decreases in the local-moment regime. This bound does not determine the actual cost of preparing the state. The SREs are the same in every fermion-to-qubit encoding that represents Majorana operators by Pauli strings, but they depend on the single-particle basis. A transformation to the eigenmodes of the hopping Hamiltonian removes the magic of the free ground state entirely, but it leaves the non-Gaussianity of every state unchanged. Fermionic non-Gaussianity thus quantifies correlations beyond a Gaussian description, whereas qubit magic bounds the non-Clifford resources needed for the state in a given single-particle basis.

Our calculations extend to $32$ sites for $M_2$ and to $64$ sites for $M_1$ and $C_M$. The asymptotic scaling of the excess magic and its relation to the charge correlation length remain open. Away from half filling the charge does not freeze at strong interaction, so the loss of magic found here need not occur. This case and higher dimensions remain to be studied. A further open question is the minimum magic attainable under rotations of the single-particle basis, which would help to distinguish the contributions of orbital delocalization and of many-body correlations. Our results show that the interaction can drive a fermionic ground state to maximal non-Gaussianity while reducing its nonstabilizerness by an extensive amount.

\begin{acknowledgments}
J.S. acknowledges funding from the European Union through
the ERC grant TRANGINEER (grant agreement No.~101220181).
N.S. acknowledges funding from the European Union under
the Horizon Europe research and innovation programme
(Marie Sk{\l}odowska-Curie grant agreement
No.~101148213, EATTS).
The views and opinions expressed are those of the authors
only and do not necessarily reflect those of the European
Union or the European Research Council Executive Agency.
Neither the European Union nor the granting authority can
be held responsible for them.
\end{acknowledgments}

\section*{Data availability}
Data and code are available from the authors upon reasonable request.

\section*{AI Use Disclosure}
The authors used Anthropic Claude to assist with derivations in Secs.~\ref{sec:limits} and~\ref{sec:spectrum} and Appendix~\ref{app:fc}, numerical code, figures, and editing. They used OpenAI Codex to check the data and references, analyze the numerical results, update figures, and edit the manuscript. The authors take full responsibility for the content.

\appendix

\section{Numerical methods}
\label{app:sampling}

\emph{Perfect Pauli sampling.}
We group the two qubits of each site into one MPS site of local dimension $d_{\mathrm{loc}}=4$ and bring the MPS to right-canonical form, $\sum_s B_i^s B_i^{s\dagger} = \openone$. The sixteen local Pauli operators $\sigma_a$, written in the local basis of Sec.~\ref{sec:model}, obey $\sum_a (\sigma_a)_{ss'} (\sigma_a)_{tt'} = 4\,\delta_{st'}\delta_{s't}$. With this identity and the canonical form, the sum of $\langle P\rangle^2$ over all strings that share a prefix $(a_1,\dots,a_k)$ can be carried out exactly. The marginal probability of the prefix under $\Xi$ is
\begin{equation}
\pi(a_1,\dots,a_k) = \frac{\|\ell_k\|_F^2}{4^{k}},
\quad
\ell_k = \mathcal{T}^{a_k}\!\circ\cdots\circ \mathcal{T}^{a_1}[\ell_0],
\label{eq:marginal}
\end{equation}
with $\ell_0 = 1$ and $\mathcal{T}^{a}[\ell] = \sum_{ss'} (\sigma_a)_{ss'}\, B^{s\,\dagger} \ell\, B^{s'}$. The conditional probability of the operator on site $k{+}1$ is $p(a_{k+1}|a_1\dots a_k) = \|\ell_{k+1}\|_F^2/(4\|\ell_k\|_F^2)$. The sixteen conditionals sum to unity, which we check numerically at every step. Drawing one operator per site from these conditionals produces a string with probability $\Xi_P$, and after the full sweep $\ell_L = \langle P\rangle$. At each site we form $T^{ss'} = (B^s)^\dagger \ell\, B^{s'}$ once and obtain the sixteen candidates as linear combinations, so one sample costs $O(L\, d_{\mathrm{loc}}^2\, \chi^3)$ operations and $O(\chi^2)$ memory for bond dimension $\chi$.

\emph{Exact sums with symmetries.}
For $M_2$ on the open chain with $L=10$ and on closed rings we order the modes with all up-spin modes first, which does not change the SREs (Sec.~\ref{sec:model}). The ground state is then a real matrix $\Psi(s_\uparrow,s_\downarrow)$ on the sector with $L/2$ electrons of each spin. A Pauli string is specified by the set of qubits on which it has $X$ or $Y$ and by the set on which it has $Y$ or $Z$. For a fixed first set, the sum of $\langle P\rangle^4$ over the second set is a Hadamard transform of a matrix built from $\Psi$. This sum is the same for all first sets related by a site translation, a reflection, or the exchange of the two spin species, which are symmetries of the ground state. We therefore evaluate one set per orbit, $89\,098$ instead of $4\,194\,304$ for the ring with $L=12$. On the open chain only the reflection and the spin exchange apply. The method reproduces the direct sums for all rings and open chains with $L\le8$ to $10^{-9}$. For the Heisenberg chain, which has one qubit per site, the exact sums reach $L=18$ for $M_2$ and $L=10$ for $C_M$.

\emph{Statistical error of $M_2$.}
$M_2$ is harder to sample than $M_1$, because rare strings with large $\langle P\rangle^2$ dominate the sample mean that estimates $\Pi_2$. The relative variance of a single sample is $e^{2(M_2-M_3)}-1$, with $M_3$ the SRE of index three, and it grows quickly with the length. At $U=0$ the relative standard deviation per string increases from $2.4$ at $L=12$ to $12$ at $L=32$. For $L=32$ and $U\le4t$ the largest of the $16\,000$ strings contributes between $5\%$ and $30\%$ of the sample mean. The error bars of $M_2$ are computed from the sample variance, and at individual points of this range they are themselves uncertain. We therefore do not use these runs to determine the position and the height of the maximum of $M_2$.

\emph{Importance sampling.}
The variance can be reduced by drawing the strings from a different distribution. Biased sampling in the Pauli basis has been used before to find the stabilizer group of an MPS~\cite{LamiCollura2024stab}. Here we choose the operator on site $k{+}1$ with a probability proportional to $p(a_{k+1}|a_1\dots a_k)^{\beta}$, with $\beta=1.8$, so that strings with large $\langle P\rangle^2$ are drawn more often. If a string is drawn with total probability $q_P$, the sample mean of $\langle P\rangle^2\,\Xi_P/q_P$ is an unbiased estimate of $\Pi_2$ for any $\beta>0$, and $\beta=1$ is perfect sampling. For the ring with $L=24$ near its maximum, the relative variance per string decreases from about $100$ to $0.5$, and no string contributes more than $0.2\%$ of any sample mean. The estimates agree with the exact $M_2$ near the maximum of open chains and rings with $L=8$ and $10$ to within $0.0015$ nats, which is $1.1$ standard errors or less. For the ring with $L=12$ and $U=2.8t$ we obtain $6.858(4)$, compared with the exact value $6.865$.

\section{Numerical parameters and convergence}
\label{app:convergence}

\begin{figure*}[t]
\centering
\includegraphics[width=0.96\textwidth]{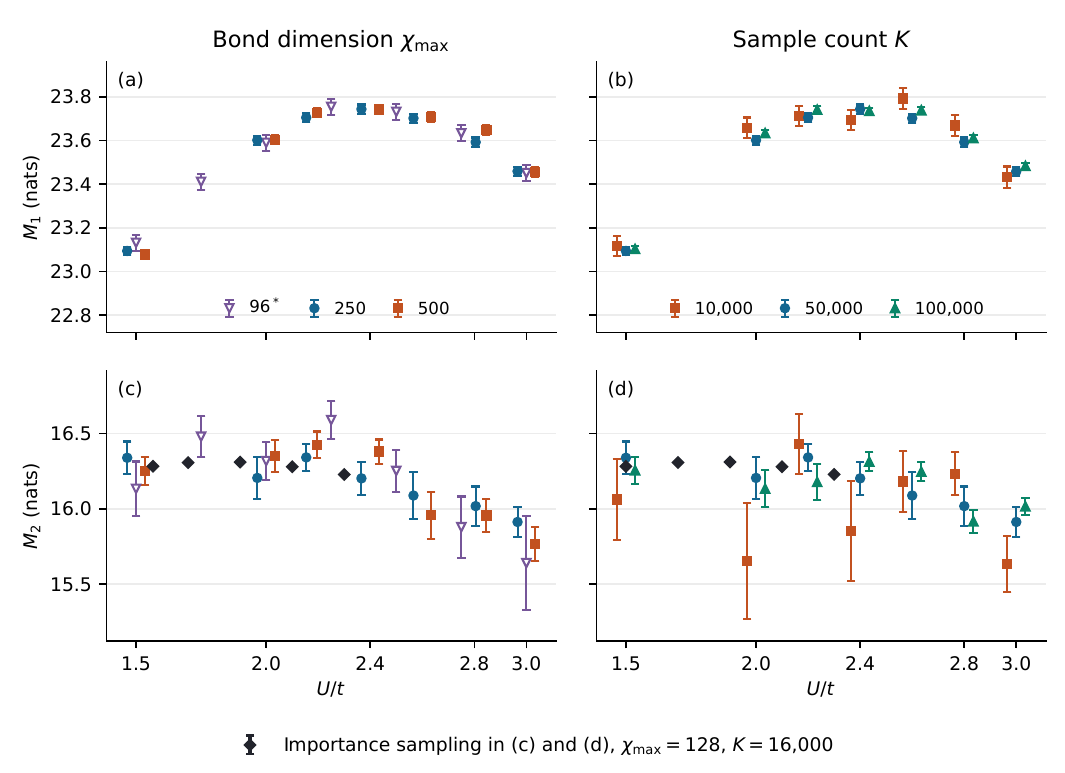}
\caption{Convergence of $M_1$ (top) and $M_2$ (bottom) for the open chain at $L=32$. (a,c) Circles and squares compare $\chi_{\max}=250$ and $500$ at fixed $K=50\,000$ perfect samples. Open triangles ($96^\ast$) show the original Fig.~\ref{fig:density} estimates at $K=16\,000$ for reference. (b,d) Sample counts at fixed $\chi_{\max}=250$. The blue circles in both columns represent the same run. Black diamonds show the importance-sampling estimates used for the peak fit in Table~\ref{tab:densities}. Error bars give nominal standard errors of sampling. Some points are displaced horizontally for clarity.}
\label{fig:convergence}
\end{figure*}

\emph{Perfect sampling on open chains.}
The four open chains with $12\le L\le32$ are sampled on the same grid of $18$ values of $U/t$. These runs provide the perfect-sampling data in the main panels of Fig.~\ref{fig:density} and in Figs.~\ref{fig:spectrum} and~\ref{fig:capacity} for these sizes. The dark circles in the inset of Fig.~\ref{fig:density}(b) and the peak excesses in Fig.~\ref{fig:budget} for the larger sizes use the importance sampling described in Appendix~\ref{app:sampling}. The sampled data of Fig.~\ref{fig:weight}(c) come from separate runs at $L=16$ and $32$, with $8000$ samples per value of $U/t$. We estimate the statistical error of the capacity as $C_M\sqrt{2/K}$, which assumes a normal distribution of $X_P$ and should be regarded as indicative.

The DMRG calculations conserve the particle number and $S_z$. For the perfect-sampling runs with $12\le L\le32$ the bond dimension is $64$ for $L=12$ and $16$, and $96$ for $L=24$ and $32$. We use $8000$ samples per value of $U/t$ for $L=12$ and $16$, $12\,000$ for $L=24$, and $16\,000$ for $L=32$, on a grid that is denser around the maximum of the magic. The largest truncation error is $1.06\times10^{-5}$, at $L=32$ and $U=0$. To check convergence we raised the bond dimension to $192$ at $U=0$ and $U=2.5t$ for every size, in separate runs with $2000$ strings per point and the same random seed at each bond dimension. $M_1$ then changes by less than $0.1\%$. The largest change of $M_2$ is $0.13$ nats, at $L=32$ and $U=0$, where the statistical error of these runs is $0.24$ nats. At all other points it is about $0.05$ nats or less.

For the $L=64$ open chain in Figs.~\ref{fig:density}(a) and~\ref{fig:capacity}(a), we instead represent the two modes of each site by adjacent MPS sites of local dimension two. We use bond dimension $250$ and draw $50\,000$ Pauli strings at each of $17$ values of $U/t$. For the sample variance $s^2$ of $X_P$ we estimate the standard error as
\begin{equation*}
\left[\frac{\hat\mu_4-(K-3)s^4/(K-1)}{K}\right]^{1/2},
\end{equation*}
where $\hat\mu_4$ is the sample mean of $(X_P-\overline X)^4$. The error bars describe sampling at a fixed interaction and bond dimension. Two checks with $10\,000$ strings per point at bond dimensions $250$ and $500$ give maximal sampled increases in $m_1$ of $11.3\%$ and $10.8\%$, respectively, on grids of $17$ and $15$ points. At $U/t=6$ the two estimates of $C_M/(2L)$ are $0.391$ and $0.388$. The perfect-sampling estimates of $M_2$ at this length fluctuate too much to resolve the small excess over the free state, so we restrict the $M_2$ analysis to $L\le32$.

\emph{Importance sampling.}
For rings with $L=16$, $24$, and $32$ we use bond dimension $256$, with DMRG truncation errors up to $2\times10^{-4}$. We draw $16\,000$ strings for $L=16$ and $24$ and $8000$ for $L=32$ at each of five values of $U/t$ around the maximum. We use $M_2(0)=8.453810$ at $L=16$ and the approximation $M_2(0)\simeq2L(1-\ln2)-2\ln2+0.3326/L$ at $L=24$ and $32$. The statistical errors of $\Delta M_2^+$ are between $0.003$ and $0.007$ nats. Near the maximum, raising the bond dimension to $400$ for $L=16$ and $24$ and to $512$ for $L=32$ changes $M_2$ by less than $0.01$ nats, which is within the statistical error. At $U=0$, where the state is hardest to truncate, $M_2$ converges more slowly and from above. With bond dimension $512$ the sampled value at $L=32$ is still $0.028(7)$ nats above the free-state benchmark, which is why we use that benchmark for the subtraction. Allowing for a smaller bias of this kind near the maximum, we quote uncertainties of $0.01$ nats for $L=16$ and $24$ and $0.02$ nats for $L=32$. Perfect sampling with $10^5$ strings per point gives $0.96(1)$ and $1.18(3)$ nats at $L=16$ and $24$, in agreement with these values.

For open chains with $L=12$ to $32$ we use bond dimension $128$, with truncation errors up to $3.5\times10^{-6}$, and $16\,000$ strings at $U=0$ and at each of five values of $U/t$ around the maximum. At $L=32$, raising the bond dimension to $256$ changes $M_2$ by $0.001$ nats at $U=0$ and by less than $10^{-3}$ nats at $U=1.9t$, below the statistical errors of $0.004$ and $0.007$ nats. These runs give the open-chain values for $L\ge12$ in Table~\ref{tab:densities}.

For the Heisenberg chain at $L=24$ and $32$ we obtain $M_2$ from DMRG states with bond dimension $128$ and importance sampling with $40\,000$ strings, with statistical errors below $0.001$ nats.

\emph{Convergence near the peak.}
Figure~\ref{fig:convergence} compares additional runs near the peak for $L=32$. These runs use two adjacent MPS sites per physical site, as for $L=64$. The original $\chi_{\max}=96$ calculation groups both modes into one MPS site and uses a different sample count. We therefore isolate the effect of varying $\chi_{\max}$ by comparing the two runs with $K=50\,000$. Increasing $\chi_{\max}$ from $250$ to $500$ changes $M_1$ by less than $0.06$ nats across the range shown. At fixed $\chi_{\max}=250$, the sampling errors of $M_1$ decrease as $K$ increases. For $M_2$, fluctuations remain visible even at $K=100\,000$, and the importance-sampling estimates resolve the shallow peak more precisely.

\section{Peak extraction and finite-size analysis}
\label{app:scaling}

\emph{Peak position.}
Near its maximum $M_2(U)$ is flat, and the largest of several sampled values is biased upward by noise. We therefore fit the five values of $M_2$ around the maximum with a cubic polynomial in $\ln(U/t)$, by least squares with weights $1/\sigma_i^2$, where $\sigma_i$ is the statistical error of each value. The maximum of the fitted curve gives $U^\star$ and $\max_U M_2$. The statistical errors are the standard deviations over bootstrap replicas in which the strings at every $U$ are resampled with replacement and the fit is repeated. For the $L=10$ open chain and the $L=10,12$ rings, we maximize a cubic spline through the exact positive-$U$ grid values near the peak. For the sampled rings at $L=16,24,32$, replacing the cubic in $\ln(U/t)$ by a quadratic shifts $U^\star/t$ by about $0.03$ and the excess by up to $0.005$ nats. The bootstrap errors do not include this fit dependence. On the sampled open chains a parabola in $\ln(U/t)$ changes $\Delta M_2^+$ by less than $0.002$ nats and $U^\star$ by at most $0.04t$.

\emph{Finite-size analysis of the magic enhancement.}
Extrapolating exact XX sums through $L=14$ with the logarithmic correction in Sec.~\ref{sec:budget} gives $M_2(0)=4.64$, $6.82$, $11.34$, and $15.97$ nats for $L=12$, $16$, $24$, and $32$. The corresponding perfect-sampling estimates are $4.63(3)$, $6.78(6)$, $11.40(8)$, and $16.00(9)$, consistent with the importance-sampling estimates $4.638(2)$, $6.824(2)$, $11.343(2)$, and $15.973(3)$.

At $L=16$ the relative enhancement is $5.28(5)\%$, and at $L=32$ the excess per qubit is $0.0053(1)$ nats.

For rings we choose a closed shell at $U=0$ by imposing antiperiodic boundary conditions for $L$ divisible by four and periodic ones for $L=6,10$. From $L=4$ to $32$, $U^\star/t$ decreases from $4.43$ to $1.91(2)$. The boundary dependence also appears at fixed $U/t=2.1$. As $L$ increases from $16$ to $32$, $M_2(U)-M_2(0)$ rises from $0.89$ to $1.26$ nats on rings and falls from $0.35$ to $0.31$ nats on open chains.

Fitting the exact ring peaks for $L=8,10,12$ gives $\Delta M_2^+\simeq0.40\ln L-0.14$. Using the unrounded coefficients gives $0.98$, $1.14$, and $1.26$ nats at $L=16,24,32$, compared with $0.98(1)$, $1.16(1)$, and $1.30(2)$ from importance sampling. A saturating form $a+b/L$ fitted to the same three sizes gives only $1.06$ nats at $L=32$. The slope with respect to $\ln L$ increases from $0.40$ between $L=8$ and $10$ to $0.51(8)$ between $L=24$ and $32$. The larger rings thus lie slightly above the logarithmic fit. A small extensive contribution or a crossover at larger $L$ remains possible.

\emph{Strong-coupling loss and non-Gaussianity.}
To estimate $s_2^{\mathrm{Heis}}$ we fit $M_2^{\mathrm{Heis}}(L)$ to a linear term and a constant with either a logarithmic correction or corrections in powers of $1/L$. The extrapolation is sensitive to this choice because $M_2^{\mathrm{Heis}}(L)/L$ is still only $0.201$ at $L=32$. The spread of extrapolated values therefore measures sensitivity to the chosen fit forms and does not provide a statistical confidence interval.

Although $M_G(U^\star)$ increases with $L$, the non-Gaussianity per mode at the peak falls from $0.22$ nats at $L=16$ to $0.15$ at $L=32$ as the peak shifts toward weaker coupling.

\emph{Shannon entropy.}
At $L=12$ the increase in $M_1$ from the free value to the largest sampled value is $1.15(4)$ nats. At $L=64$, $m_1$ rises from $0.3575$ at $U=0$ to $0.3970$ at $U/t=2.2$. The value $0.3966$ at $U/t=2.4$ is comparable within sampling uncertainty. We fit the relative increase to $a+b/L$ with equal weights for $L=12,16,24,32,64$. The largest grid values give $a=9.0\%$. Evaluating all sizes at $U/t=2$ instead gives $a=9.4\%$. This comparison tests the choice of interaction at fixed fitting form.

\section{Dimer}
\label{app:dimer}

At half filling the ground state of the dimer lies in the space spanned by the singlet of two singly occupied sites, $\ket{S}=(\ket{\uparrow,\downarrow}-\ket{\downarrow,\uparrow})/\sqrt2$, and the symmetric combination of the doubly occupied states, $\ket{D}=(\ket{\uparrow\downarrow,0}+\ket{0,\uparrow\downarrow})/\sqrt2$. In the basis $(\ket{S},\ket{D})$, Eq.~\eqref{eq:H} becomes
\begin{equation}
H_{\mathrm{dimer}}=
\begin{pmatrix}
-U & -2t\\
-2t & 0
\end{pmatrix},
\end{equation}
and its ground state is
\begin{equation}
\ket{\psi_0}
=\cos\theta\,\ket{S}+\sin\theta\,\ket{D},
\qquad
\tan(2\theta)=\frac{4t}{U},
\label{eq:psi0}
\end{equation}
with $\theta\in(0,\pi/4]$ for $U\ge0$. All the dimer results depend on the single variable $u=\sin^2(2\theta)=16t^2/(U^2+16t^2)$, which decreases from $1$ at $U=0$ to $0$ at $U\to\infty$. Summing over the $256$ Pauli strings gives $\Pi_2=1-u+u^2$ and hence Eq.~\eqref{eq:M2dimer}. The maximum is at $u=1/2$, that is, $U/t=4$, where $M_2=\ln\tfrac43$.

The non-Gaussianity follows from the natural-orbital occupations. For each spin species the matrix $\gamma$ has the eigenvalues $(1\pm\sqrt u)/2$, so
\begin{equation}
M_G=4\,h\!\left(\frac{1+\sqrt u}{2}\right),
\quad
h(p)=-p\ln p-(1-p)\ln(1-p),
\label{eq:MGdimer}
\end{equation}
which increases monotonically with $U$ from $0$ to its maximum, $4\ln2$. 

\section{Double occupancy}
\label{app:docc}

\emph{Thermodynamic limit.}
The double occupancy follows from the Lieb--Wu energy per site~\cite{LiebWu1968}. For the model without the chemical-potential term of Eq.~\eqref{eq:H} it is
\begin{equation}
e_{\mathrm{std}}(U) = -4t\int_0^\infty \frac{d\omega}{\omega}\,
\frac{J_0(\omega)J_1(\omega)}{1 + e^{\omega U/2t}},
\label{eq:LiebWu}
\end{equation}
where $J_0$ and $J_1$ are Bessel functions. The Hellmann--Feynman theorem then gives
\begin{equation}
d(U) = \frac{\partial e_{\mathrm{std}}}{\partial U},
\label{eq:docc}
\end{equation}
which we evaluate by numerical quadrature. It decreases monotonically from $1/4$ at $U=0$.

\emph{Finite chains.}
For a finite chain, $\bar d<1/4$ at every $U>0$ follows from the concavity of the ground-state energy in $U$, whose slope is $L\bar d$ up to a constant. If $\bar d$ were equal to $1/4$ at some $U_1>0$, it would equal $1/4$ on the whole interval $[0,U_1]$ and the energy would be linear in $U$ there. The free determinant has exactly this energy, so it would be a ground state for all $U$ in the interval. It would then have to be an eigenstate of the total number of doubly occupied sites, $\sum_i n_{i\uparrow}n_{i\downarrow}$, which it is not.

\section{Charge-active weight}
\label{app:fc}

Every Pauli string either commutes or anticommutes with $Q_i=Z_{i\uparrow}Z_{i\downarrow}$, so that $Q_i P Q_i=s_i(P)P$ with $s_i(P)=\pm1$. The orthogonality of Pauli strings, $2^{-n}\sum_P \operatorname{Tr}(AP)\operatorname{Tr}(BP) = \operatorname{Tr}(AB)$, and the purity of the state give
\begin{equation}
\sum_P s_i(P)\,\Xi_P
=\operatorname{Tr}(\rho\, Q_i\,\rho\, Q_i)
=\langle Q_i\rangle^2.
\label{eq:parity}
\end{equation}
The strings with $s_i=-1$ are exactly those that are charge-active at site $i$. Since the weights sum to one, their total weight is $(1-\langle Q_i\rangle^2)/2$. With $\langle Q_i\rangle=1-2\langle n_i\rangle+4d_i=4d_i-1$ at half filling, this proves Eq.~\eqref{eq:fc_docc}. 

The same argument applies to a single qubit $m$. The dephasing channel $\Phi_m(\rho) = (\rho + Z_m \rho Z_m)/2$ removes from $\rho$ all strings with $X$ or $Y$ on qubit $m$ and keeps the others. For a pure state,
\begin{equation}
\sum_{P:\,P_m\in\{I,Z\}} \Xi_P
= \operatorname{Tr}\!\big[\rho\,\Phi_m(\rho)\big]
= \frac{1 + \langle Z_m\rangle^2}{2},
\label{eq:flip}
\end{equation}
so the probability that a string drawn from $\Xi$ flips mode $m$ is $(1 - \langle Z_m\rangle^2)/2$. At half filling every mode has occupation $1/2$, hence $\langle Z_m\rangle = 0$ and this probability is $\tfrac12$ at every interaction strength. The correlation between the flips of the two modes on a site depends on $U$ through the local double occupancy [Eq.~\eqref{eq:fc_docc}]. 
 With $\varepsilon_{i\sigma}=-1$ if a string flips mode $(i,\sigma)$ and $+1$ otherwise, Eq.~\eqref{eq:parity} gives $\langle\varepsilon_{i\uparrow}\varepsilon_{i\downarrow}\rangle_\Xi=(1-4d_i)^2$. The two flips are independent at $U=0$ and always paired when every site is singly occupied.

We use the dimensionless spin Hamiltonian
\begin{equation}
\mathcal H_H=\sum_{i=1}^{L-1}\left(\mathbf S_i\cdot\mathbf S_{i+1}-\frac14\right)
\end{equation}
and denote its ground-state energy by $\mathcal E_H(L)$. The constant $-1/4$ per bond must be kept, because it contributes to the double occupancy. For the Hubbard Hamiltonian without the chemical-potential term of Eq.~\eqref{eq:H}, second-order hopping gives~\cite{MacDonald1988}
\begin{equation}
E_{\mathrm{std}}(L,U)=\frac{4t^2}{U}\mathcal E_H(L)+O(t^4/U^3).
\end{equation}
The Hellmann--Feynman theorem, $L\bar d=\partial E_{\mathrm{std}}/\partial U$, and Eq.~\eqref{eq:fc_docc} then give
\begin{align}
\bar d&=-\frac{4\mathcal E_H(L)}{L}(t/U)^2+O((t/U)^4),\nonumber\\
f_c&=-\frac{16\mathcal E_H(L)}{L}(t/U)^2+O((t/U)^4).
\label{eq:fc_finite}
\end{align}
In terms of the energy $E_H(L)$ of the conventional Heisenberg Hamiltonian $\sum_i\mathbf S_i\cdot\mathbf S_{i+1}$, one has $\mathcal E_H(L)=E_H(L)-(L-1)/4$.
 In the thermodynamic limit the Bethe~ansatz gives an energy per bond of $1/4-\ln2$
 , so $\mathcal E_H(L)/L\to-\ln2$ and Eq.~\eqref{eq:fc_bulk} follows.

\bibliographystyle{apsrev4-2}
\bibliography{references}

\end{document}